\documentclass[a4paper,11pt]{article}
\ifdefined\pdfoutput\pdfoutput=1\fi

\usepackage[margin=1in]{geometry}
\usepackage{mathtools}

\usepackage{amsfonts}
\usepackage{amssymb}
\usepackage{amsmath}
\usepackage{cancel}
\usepackage{tikz}
\usepackage{tikz-cd}
\usepackage{hyperref}
\usepackage{tabularx}
\usepackage{array}
\newcolumntype{Y}{>{\centering\arraybackslash}X}
\usepackage{booktabs}
\usepackage{pgfplots}
\pgfplotsset{compat=1.18}
\usepackage{microtype}

\newcommand{\id}{\mathbf{1}}

\title{Mirrors of Reid's pagodas from five-brane webs with seven-branes}
\author{Andr\'es Collinucci\\[0.6em]
{\small\itshape Physique Th\'eorique et Math\'ematique and International Solvay Institutes}\\
{\small\itshape Universit\'e Libre de Bruxelles, C.P.~231, 1050 Brussels, Belgium}}\date{\today}

\begin{document}
\maketitle

\begin{abstract}
    Webs of 5-branes that can terminate on 7-branes are Leung--Vafa dual to non-toric local Calabi--Yau threefolds. Through an alternative chain of dualities, we construct their corresponding mirrors. In this paper, we focus on Reid's Pagoda geometries, where, curiously, this chain of dualities executes a kind of \emph{reverse Hori--Vafa} mirror map.
\end{abstract}

\tableofcontents

\section{Introduction}
The construction of mirror Calabi--Yau varieties is a vast subject that has been developed extensively both in the physics and mathematics literature. The subject began with the original papers where the first few mirror pairs were discovered and analyzed \cite{Greene:1990ud, Candelas:1990rm} (among many more), and where the significance of this correspondence was understood. Followed by Kontsevich's conjecture, along with the famous SYZ conjecture \cite{Strominger:1996it} which gave a clear string theory interpretation of mirror symmetry in terms of T-duality, the subject took on a life of its own for the past three decades, with very distinct ramifications, some focusing on how to construct mirrors to given threefolds, some focused on how to compute invariants.

Among the most notable methods for constructing mirror threefolds is the Hori--Vafa method \cite{Hori:2000kt}, which is based on a dualization procedure from the viewpoint of the worldsheet of a string probing a CY threefold. Other methods based on the worldsheet were known already in the nineties \cite{Berglund:1991pp}.
As far as the author is aware, physics methods such as the ones cited above always have either a noncompact toric CY threefold, or a compact complete intersection inside a toric ambient space as their input. For those two classes of varieties, the Hori--Vafa method is especially powerful, since it not only provides a construction of the mirror threefold, but also allows one to explicitly construct Lagrangian submanifolds corresponding to the BPS A-branes that are mirror to the holomorphic B-branes on the original side.

The question the author is interested in is the possibility of constructing mirrors for non-toric noncompact threefolds.

In this paper, we will explore a novel way to go about this that exploits a particular chain of dualities starting from IIB with $(p,q)$ 5-brane networks with $(p,q)$ 7-branes. This paper was born from a serendipitous finding: in \cite{Collinucci:2026kom} the author develops a systematic method for dualizing such webs to non-toric non-compact CY threefolds. Essentially the method comes down to tracking a T-duality to IIA and an M-theory uplift. In absence of 7-branes, such brane webs have been known to dualize to toric threefolds, as understood in \cite{Leung:1997tw}. However, once 5-branes are allowed to end on 7-branes, as described in detail in \cite{Benini:2009gi}, the duality to CY threefolds becomes less obvious. Recent progress has been made via several angles of attack. On the mathematical side, the work of \cite{Alexeev:2024bko} proposes a general procedure. On the physics side, numerous works have appeared recently, notably \cite{Arias-Tamargo:2024fjt, CarrenoBolla:2024fxy, CarrenoBolla:2025rkv, Bourget:2023wlb, Bourget:2026cll, Bourget:2026hsg, Arguz:2026qno, DeMarco:2026jyj, Franco:2026gnm}. In \cite{Collinucci:2026kom} the present author proposes a physical way to account for 7-branes in such a chain of dualities. We will primarily make use of that technology in an adapted form.

By working out one of the simplest applications of the methods developed there, one stumbles upon a family of threefolds known as \emph{Reid's pagoda}: a family of hypersurfaces indexed by an integer $k$ of the form
\begin{equation}
    u v = z^{2 k}-w^2\,.
\end{equation}
The $k=1$ case is the conifold. For $k>1$, this family of geometries exhibits many peculiar features that have been explored in detail in \cite{Sangiovanni:2024nfz, DeMarco:2022dgh, Collinucci:2021wty, Collinucci:2026pcr, Collinucci:2022rii, Collinucci:2021ofd, Collinucci:2025rrh, Closset:2020scj}. One of the salient features of the $k$-th pagoda is the fact that its genus-zero, degree-1 Gopakumar--Vafa invariant is $n_{g=0}^{d=1} = k$ despite the fact that, as a geometry, it admits a small resolution with a single exceptional $\mathbb{P}^1$. Such an intriguing feature begs for deeper understanding. One approach to elucidate the BPS spectrum of a threefold is to find its mirror threefold.

In this paper, we will present a construction for the mirror of the \emph{deformed} Pagoda. We will also touch upon the \emph{resolved} Pagoda, leaving a detailed analysis for future work. The construction of non-toric CY threefolds in \cite{Collinucci:2026kom} comes equipped with a roadmap to constructing their mirrors. We will summarize it in the next section. Afterwards we will proceed with the examples of the conifold and Reid's Pagoda. In upcoming work, R.\ Valandro will present an alternate construction for the mirror of Reid's pagoda \cite{Valandro:2027}.

\section{M-theory duals of 5/7-brane webs: A summary} \label{sec:summary}
We briefly recall the elements of \cite{Collinucci:2026kom} needed in the rest of this paper. Consider a Type~IIB system of $k$ D5-branes ending on $N$ D7-branes, with $x_9$ compactified on a circle of radius $R_9$:
\begin{equation*}
    \begin{array}{ccccccccccc}
         &  0&1&2&3&4&5&6&7&8&9\\
         {\rm D}5&-&-&-&-&-&(-\infty,0]&&&&\\
         {\rm D}7&-&-&-&-&-& &&-&-&-\\
         S^1&&&&&&&&&&-
    \end{array}
\end{equation*}
At distances much larger than $R_9$, the D5/D7 junctions smooth out into logarithmic spikes $x_5 \sim \log(|x_7+i x_8|)$ on the D7-brane worldvolume. T-dualizing along $x_9$ to Type~IIA turns the entire configuration into a single smooth D6-brane wrapping a holomorphic curve $\Sigma_{\rm D6}$ in the complexified variables
\begin{equation}
    \big( z:=x_7+ i x_8 \,,\quad w_\pm:=e^{\pm(x_5+i \tilde x_9)/\tilde R_9} \big) \quad \in \quad \mathbb{C} \times\mathbb{C}^*\,, \qquad \tilde{R}_9 := \frac{\alpha'}{R_9}\,.
\end{equation}
In the coherent sheaf (D8/anti-D8) description, the D6-brane is realized as the cokernel $\mathcal{S}_{\rm D6} = \operatorname{coker}(T)$ of a $(k+N)\times(k+N)$ \emph{tachyon matrix} $T$, whose determinant $\det T = 0$ defines $\Sigma_{\rm D6}$. For a partition $\lambda = [\lambda_1,\dots,\lambda_N]$ of $k$,
\begin{equation}
T_{[\lambda]} \;=\;
\begin{pmatrix}
z\,\id_k - J_\lambda & \widetilde{Q}_\lambda \\[4pt]
Q_\lambda & w_-\,\id_N
\end{pmatrix} ,
\qquad
J_\lambda \;=\; \bigoplus_{i=1}^{N} J_{\lambda_i}\,,
\label{eq:tachyon-partition}
\end{equation}
where $J_{\lambda_i}$ is the nilpotent Jordan block of size $\lambda_i$ (with $1$'s on the superdiagonal) and $Q_\lambda = \bigoplus_i (q_i,0,\dots,0)$, $\widetilde{Q}_\lambda = \bigoplus_i (0,\dots,0,\tilde q_i)^\top$ encode the D5/D7 couplings. Taking the Schur complement over the D7 block (using $w_+ w_- = 1$) yields the spectral curve
\begin{equation}
w_+^N \det T_{[\lambda]} \;=\; \prod_{i=1}^{N} \Big( z^{\lambda_i} - w_+\, q_i \tilde q_i \Big) = 0\,.
\label{eq:spectral-partition}
\end{equation}

This mirrors Witten's M5-brane curves \cite{Witten:1997sc},
\begin{equation}
    \Sigma: \qquad \sum_{i=0}^N w_+^{i}\,P_{i}(z) = 0  \quad \subset \quad \mathbb{C} \times \mathbb{C}^*\,,
\end{equation}
where $N$ counts the parallel NS5-branes (here D7-branes), $\deg P_i(z)$ counts the suspended D4-branes (here D5-branes) between the $i$-th and $(i+1)$-th branes for $1 \le i \le N-1$, and $\deg P_0(z)$, $\deg P_N(z)$ count the semi-infinite branes extending to $x_5 \to -\infty$ and $x_5 \to +\infty$, respectively.

\section{Mirror symmetry} \label{sec:2routes}
We will explore two duality routes starting from a Type~IIB brane-web configuration, leading to a pair of CY threefolds $X_3$ and $\widetilde{X}_3$. Route~1 is the Leung--Vafa dual, which is toric in the absence of 7-branes and non-toric once 7-branes are included. Route~2 produces the mirror threefold $\widetilde{X}_3$ via an M5/NS5-brane uplift \emph{\`a la} Witten \cite{Witten:1997sc}.

\subsection{Route 1: Leung--Vafa duality} \label{sec:route1}
Tracking the Leung--Vafa chain modified to include D7-branes gives:
\begin{equation*}
\begin{gathered}
\begin{tabular}{r@{\quad\vline\quad}l}
    \textbf{Type IIB} &
    \begin{tabularx}{0.68\textwidth}{r *{10}{Y}}
        & 0 & 1 & 2 & 3 & 4 & 5 & 6 & 7 & 8 & 9 \\
        \hline
        \rule{0pt}{2.5ex}%
        $\mathrm{D}5$  & $-$ & $-$ & $-$ & $-$ & $-$ & \makebox[0pt]{$(-\infty,0]$} &     &     &     &     \\
        $\mathrm{NS}5$ & $-$ & $-$ & $-$ & $-$ & $-$ &               & $-$ &     &     &     \\
        $\mathrm{D}7$  & $-$ & $-$ & $-$ & $-$ & $-$ &               &     & $-$ & $-$ & $-$ \\
        $T^3$          &     &     &     &     &  $-$   &               &     &     &   $-$  & $-$ \\[0.8ex]
    \end{tabularx}
    \\[2ex]
    & \quad\ \Bigg\downarrow\ \text{\footnotesize T-duality along $x_9$}
    \\[2ex]
    \textbf{Type IIA} &
    \begin{tabularx}{0.68\textwidth}{r *{10}{Y}}
        & 0 & 1 & 2 & 3 & 4 & 5 & 6 & 7 & 8 & 9 \\
        \hline
        \rule{0pt}{2.5ex}%
        $\mathrm{D}6$       & $-$ & $-$ & $-$ & $-$ & $-$ & \makebox[0pt]{$(-\infty,0]$} &     &     &     & $-$ \\
        $\mathrm{TN}$       &     &     &     &     &     & $-$           &     & $-$ & $-$ & $-$ \\
        $\mathrm{D}6$       & $-$ & $-$ & $-$ & $-$ & $-$ &               &     & $-$ & $-$ &     \\
        $\widetilde{T^3}$          &     &     &     &     &  $-$   &               &     &     &   $-$  & $-$ \\[0.8ex]
    \end{tabularx}
    \\[2ex]
    & \quad\ \Bigg\downarrow\ \text{\footnotesize lift to M-theory}
    \\[2ex]
    \textbf{M-theory} &
    \quad\ $X_3$
\end{tabular}
\end{gathered}
\end{equation*}
Here the D6-branes merge into a smooth holomorphic curve $\Sigma_{\rm D6}$, and lifting to M-theory produces a $\mathbb{C}^*$-fibration collapsing over $\Sigma_{\rm D6}$, yielding the (in general non-toric) CY threefold $X_3$ (reducing to the toric construction of \cite{Leung:1997tw} in the absence of 7-branes).

\subsection{\texorpdfstring{Route 2: From 5-brane web to mirror $\widetilde X_3$}{Route 2: From 5-brane web to mirror X3}} \label{sec:route2}
The orthogonal chain of dualities leading to the mirror threefold $\widetilde{X}_3$ is:
\begin{equation*}
\begin{gathered}
\begin{tabular}{r@{\quad\vline\quad}l}
    \textbf{Type IIB} &
    \begin{tabularx}{0.72\textwidth}{r *{10}{Y}}
        & 0 & 1 & 2 & 3 & 4 & 5 & 6 & 7 & 8 & 9 \\
        \hline
        \rule{0pt}{2.5ex}%
        $\mathrm{D}5$  & $-$ & $-$ & $-$ & $-$ & $-$ & $(-\infty,0]$ &     &     &     &     \\
        $\mathrm{NS}5$ & $-$ & $-$ & $-$ & $-$ & $-$ &               & $-$ &     &     &     \\
        $\mathrm{D}7$  & $-$ & $-$ & $-$ & $-$ & $-$ &               &     & $-$ & $-$ & $-$ \\
        $T^3$          &     &     &     &     & $-$ &               &     &     & $-$ & $-$ \\[0.8ex]
    \end{tabularx}
    \\[2ex]
    & \quad\ \Bigg\downarrow\ \text{\footnotesize T-duality along $x_4$}
    \\[2ex]
    \textbf{Type IIA} &
    \begin{tabularx}{0.72\textwidth}{r *{10}{Y}}
        & 0 & 1 & 2 & 3 & 4 & 5 & 6 & 7 & 8 & 9 \\
        \hline
        \rule{0pt}{2.5ex}%
        $\mathrm{D}4$        & $-$ & $-$ & $-$ & $-$ &     & $(-\infty,0]$ &     &     &     &     \\
        $\mathrm{NS}5$       & $-$ & $-$ & $-$ & $-$ & $-$ &               & $-$ &     &     &     \\
        $\mathrm{D}6$        & $-$ & $-$ & $-$ & $-$ &     &               &     & $-$ & $-$ & $-$ \\
        $\widetilde{T^3}$    &     &     &     &     & $-$ &               &     &     & $-$ & $-$ \\[0.8ex]
    \end{tabularx}
    \\[2ex]
    & \quad\ \Bigg\downarrow\ \text{\footnotesize lift to M-theory}
    \\[2ex]
    \textbf{M-theory} &
    \begin{tabularx}{0.78\textwidth}{r *{11}{Y}}
        & 0 & 1 & 2 & 3 & 4 & 5 & 6 & 7 & 8 & 9 & 10 \\
        \hline
        \rule{0pt}{2.5ex}%
        $\mathrm{M}5$        & $-$ & $-$ & $-$ & $-$ &     & $(-\infty,0]$ &     &     &     &     & $-$ \\
        $\mathrm{M}5'$       & $-$ & $-$ & $-$ & $-$ & $-$ &               & $-$ &     &     &     &     \\
        $\mathrm{TN}$        &     &     &     &     & $-$ & $-$           & $-$ &     &     &     & $-$ \\
        $\widetilde{T^4}$    &     &     &     &     & $-$ &               &     &     & $-$ & $-$ & $-$    \\[0.8ex]
    \end{tabularx}
    \\[2ex]
    & \quad\ \Bigg\downarrow\ \text{\footnotesize Reduction to IIA along $x_9$}
    \\[2ex]
    \textbf{Type IIA$'$} &
    \begin{tabularx}{0.72\textwidth}{r *{10}{Y}}
        & 0 & 1 & 2 & 3 & 4 & 5 & 6 & 7 & 8 & 10 \\
        \hline
        \rule{0pt}{2.5ex}%
        $\mathrm{NS}5$       & $-$ & $-$ & $-$ & $-$ &     & $(-\infty,0]$ &     &     &     & $-$ \\
        $\mathrm{NS}5'$      & $-$ & $-$ & $-$ & $-$ & $-$ &               & $-$ &     &     &     \\
        $\mathrm{TN}$        &     &     &     &     & $-$ & $-$           & $-$ &     &     & $-$ \\
        $\widetilde{\widetilde{T^3}}$    &     &     &     &     & $-$ &               &     &     & $-$ &   $-$  \\[0.8ex]
    \end{tabularx}
    \\[2ex]
    & \quad\ \Bigg\downarrow\ \text{\footnotesize T-duality along $x_8$}
    \\[3ex]
    \textbf{Mirror CY} &
    \quad\ $\widetilde{X}_3$
\end{tabular}
\end{gathered}
\end{equation*}
In the last two steps, the M5/M5$'$ pair (and likewise the NS5/NS5$'$ pair) recombines into a smooth brane wrapping a Riemann surface $\widetilde{\Sigma}$, and the final T-duality along $x_8$ turns $\widetilde{X}_3$ into a $\mathbb{C}^*$-fibration over the Taub--NUT space that degenerates over $\widetilde{\Sigma}$.

\subsection{Worldvolume flux on the cylinder} \label{sec:poisson}
Because the final step of Route~2 is T-duality along $x_8$, we must compactify $x_8$ on a circle of radius $R_8$ in addition to $S^1_9$, so that the internal D7-brane worldvolume is $M_3 = \mathbb{R}_{x_7} \times T^2_{89}$. This introduces an important new degree of freedom: worldvolume flux along the $T^2_{89}$-torus.

On the D7-brane, BPS D5-brane endpoints at $(x_7^i, x_8^i, x_9^i)$ with charges $q_i \in \mathbb{Z}$ act as magnetic monopoles for the worldvolume gauge field $F$ and obey the 3d Bogomol'nyi equation
\begin{equation} \label{eq:bogomolnyi}
    d\phi_5 = 2\pi\alpha' \ast_3 F\,, \qquad dF = 2\pi \sum_i q_i\,\delta^{(3)}(\vec{x} - \vec{x}_i)\,.
\end{equation}
In the asymptotic 1d regime $|x_7| \gg R_8 \gg R_9 \gg \sqrt{\alpha'}$, the linking 2-cycle $L_2$ around the D5-brane endpoints splits into two disconnected tori,
\begin{equation}
    L_2 = \bigl[T^2_{89} \times \{x_7^+\}\bigr] - \bigl[T^2_{89} \times \{x_7^-\}\bigr]\,.
\end{equation}
Dirac quantization therefore applies separately at $x_7 \to \pm\infty$:
\begin{equation}
    \int_{T^2_{89} \times \{x_7^\pm\}} F = 2\pi n_\pm\,, \qquad n_+ - n_- = \sum_i q_i = n\,,
\end{equation}
leaving a free integer $n_- \in \mathbb{Z}$ that parametrizes the background $T^2_{89}$ magnetic flux. Integrating $\partial_7 \phi_5 = 2\pi\alpha' F_{89}$ gives the piecewise-linear asymptotic profile
\begin{equation}
    \phi_5(x_7) \;\sim\; \frac{\alpha'}{R_8 R_9}\,n_\pm\,x_7 \qquad \text{as } x_7 \to \pm\infty\,.
\end{equation}

Under T-duality along $x_9$, the gauge potential dualizes to $\phi_9 = 2\pi\alpha' A_9$, and \eqref{eq:bogomolnyi} becomes the Cauchy--Riemann equation for $\phi_5 + i\phi_9$ on the cylinder $\mathbb{C}^*_U$ with coordinate $U := e^{(x_7 + i x_8)/R_8}$. The periodic variable $w_+ := e^{(\phi_5 + i\phi_9)/\tilde{R}_9}$ then obeys:
\begin{itemize}
    \item Locally near each D5-brane endpoint $U_i := e^{z_i/R_8}$, $w_+(U)$ has a zero/pole of order $q_i$, matching $(z - z_i)^{q_i} \sim (U - U_i)^{q_i}$.
    \item Asymptotically, $w_+(U) \sim U^{n_+}$ as $U \to \infty$ and $w_+(U) \sim U^{n_-}$ as $U \to 0$, with $n_+ - n_- = \sum_i q_i$. Single-valuedness of $w_+$ under $x_8 \mapsto x_8 + 2\pi R_8$ is precisely Dirac quantization $n_\pm \in \mathbb{Z}$.
\end{itemize}
Up to an overall constant, there is a unique rational function on $\mathbb{C}^*_U$ with these zeros/poles and asymptotics:
\begin{equation} \label{eq:cpctfunnel}
    w_+ \;\propto\; U^{n_-} \prod_i (U - U_i)^{q_i}\,.
\end{equation}
In particular, even a bare D7-brane (no D5-branes, $n_+ = n_- = n$) can carry $n$ units of $T^2_{89}$ flux, tilting its T-dual D6-brane curve to $w_+ \propto U^n$.

\section{Deformed punctured conifold}
\label{sec:conifold}

As a warm-up, we obtain the mirror of the deformed punctured conifold. The qualifier `punctured' here refers to the fact that this conifold will sit as a hypersurface inside $\mathbb{C}^2 \times (\mathbb{C}^*)^2$. However, the missing loci will not interfere with the singularity. We contrast the non-compact and compact $x_8$ setups, as compactifying $x_8$ is essential both for reaching the singular conifold point and for executing Route~2.

\subsection{\texorpdfstring{Non-compact $x_8$}{Non-compact x8}}
\label{sec:conifold-noncompact}

A single D5-brane suspended between two D7-branes along $x_5 \in [x_L, x_R]$, with $x_9$ compactified on $S^1_9$ and $x_8$ non-compact, T-dualizes via Section~\ref{sec:summary} to the smooth D6-brane curve $w_+^2 + w_+(z - z_0) + \alpha = 0$ in $\mathbb{C}_z \times \mathbb{C}^*_{w_+}$. Lifting via Route~1 gives the deformed conifold
\begin{equation}
    u v = w_+^2 + w_+\,(z - z_0) + \alpha \quad \subset \quad \mathbb{C}_z \times \mathbb{C}^*_{w_+} \times \mathbb{C}^2_{u, v}\,.
    \label{eq:conifold-noncompact-curve}
\end{equation}
This geometry can never be brought to its singular point within $\mathbb{C}_z \times \mathbb{C}^*_{w_+}$: the singular condition $\partial_z \Delta = w_+ = 0$ has no solution in $\mathbb{C}^*_{w_+}$, because the neck circle $|w_+| = \sqrt{|\alpha|}$ winds once around the non-contractible $\tilde{S}^1_9$ circle of fixed circumference $2\pi\tilde{R}_9$. Taking $\alpha \to 0$ merely pushes the left D7-brane to $x_5 \to -\infty$ ($w_+ \to 0$).

\subsection{\texorpdfstring{Compact $x_8$ with worldvolume flux}{Compact x8 with worldvolume flux}}
\label{sec:conifold-compact}
Compactifying $x_8$ on a circle of radius $R_8$ (with $U := e^{z/R_8} \in \mathbb{C}^*_U$) unlocks the possibility of turning on the $T^2_{89}$ worldvolume flux of Section~\ref{sec:poisson}. A bare D7-brane with $n$ units of flux T-dualizes to the tilted cylinder $w_+ \propto U^n$, wrapping the $(1, n)$ 1-cycle of $T^2_{8\tilde{9}}$ with slope $dx_5/dx_7 = n\,\tilde{R}_9/R_8$.

We can therefore engineer a reachable conifold singularity using just two bare D7-branes with one unit of relative flux: a tilted left brane ($n = -1$) at $U w_+ - 1 = 0$ and a flat right brane ($n = 0$) at $w_+ - 1 = 0$ (equivalently $1 - w_- = 0$), which intersect transversely at $(w_+^*, U^*) = (1, 1) \in \mathbb{C}^*_{w_+} \times \mathbb{C}^*_U$. Recombining them via constant off-diagonal couplings in the $2 \times 2$ tachyon matrix
\begin{equation}
    \mathcal{T}_{2\times 2} = \begin{pmatrix}
        U w_+-1 & -1 \\
        \mu & 1-w_-
    \end{pmatrix}
\end{equation}
and multiplying $\det \mathcal{T}_{2\times 2}$ by the unit $w_+$ gives the Route~1 threefold
\begin{align}
    u v &= (U w_+ -1)(w_+-1) + \mu\,w_+ \nonumber \\
        &= U w_+^2 - (U - U_0)\,w_+ + 1 \quad \subset \quad \mathbb{C}^*_U \times \mathbb{C}^*_{w_+} \times \mathbb{C}^2_{u,v}\,,
    \label{eq:conifold-cyl}
\end{align}
where $U_0 := \mu - 1$. At $\mu = 0$, \eqref{eq:conifold-cyl} degenerates to $u v = (U w_+ - 1)(w_+ - 1)$ with a conifold singularity right in the bulk at $(w_+^*, U^*) = (1, 1)$.

\begin{figure}[htbp]
    \centering
    \begin{tikzpicture}[scale=0.95, >=stealth]
        \draw[->, thin, gray!80!black] (-6.4, -2.25) -- (-5.6, -2.25)
            node[right, font=\scriptsize] {$x_5$};
        \draw[->, thin, gray!80!black] (-6.4, -2.25) -- (-6.4, -1.45)
            node[above, font=\scriptsize] {$x_7$};

        \node[font=\small] at (-3.6, 2.55) {$\mu \neq 0$};

        \shade[left color=blue!16, right color=red!16]
            (-5.84, 1.36) -- (-4.65, 0.17)
            .. controls (-4.40, -0.08) .. (-4.40, -0.45)
            -- (-4.40, -1.70) -- (-4.00, -1.70)
            -- (-4.00, -0.50)
            .. controls (-4.00, -0.20) .. (-3.70, -0.20)
            -- (-3.35, -0.20)
            .. controls (-3.08, -0.20) .. (-2.85, -0.43)
            -- (-1.64, -1.64) -- (-1.36, -1.36)
            -- (-2.55, -0.17)
            .. controls (-2.80, 0.08) .. (-2.80, 0.45)
            -- (-2.80, 1.70) -- (-3.20, 1.70)
            -- (-3.20, 0.50)
            .. controls (-3.20, 0.20) .. (-3.50, 0.20)
            -- (-3.85, 0.20)
            .. controls (-4.12, 0.20) .. (-4.35, 0.43)
            -- (-5.56, 1.64) -- cycle;

        \draw[thick, gray!65!black]
            (-5.84, 1.36) -- (-4.65, 0.17)
            .. controls (-4.40, -0.08) .. (-4.40, -0.45)
            -- (-4.40, -1.70)
            (-4.00, -1.70) -- (-4.00, -0.50)
            .. controls (-4.00, -0.20) .. (-3.70, -0.20)
            -- (-3.35, -0.20)
            .. controls (-3.08, -0.20) .. (-2.85, -0.43)
            -- (-1.64, -1.64)
            (-1.36, -1.36) -- (-2.55, -0.17)
            .. controls (-2.80, 0.08) .. (-2.80, 0.45)
            -- (-2.80, 1.70)
            (-3.20, 1.70) -- (-3.20, 0.50)
            .. controls (-3.20, 0.20) .. (-3.50, 0.20)
            -- (-3.85, 0.20)
            .. controls (-4.12, 0.20) .. (-4.35, 0.43)
            -- (-5.56, 1.64);

        \draw[thick, blue!65!black, fill=blue!8, rotate around={45:(-5.70,1.50)}]
            (-5.70, 1.50) ellipse (0.20 and 0.065);
        \draw[thick, red!65!black, fill=red!8]
            (-3.00, 1.70) ellipse (0.20 and 0.065);
        \draw[thick, red!65!black, fill=red!8]
            (-4.20, -1.70) ellipse (0.20 and 0.065);
        \draw[thick, blue!65!black, fill=blue!8, rotate around={45:(-1.50,-1.50)}]
            (-1.50, -1.50) ellipse (0.20 and 0.065);

        \node[font=\scriptsize] at (-5.95, 1.95) {$(+1,-1)$};
        \node[font=\scriptsize] at (-3.00, 2.05) {$(0,-1)$};
        \node[font=\scriptsize] at (-4.20, -2.05) {$(0,+1)$};
        \node[font=\scriptsize] at (-1.25, -1.95) {$(-1,+1)$};

        \draw[->, very thick] (-0.40, 0) -- (0.60, 0)
            node[midway, above, font=\small] {$\mu \to 0$};

        \node[font=\small] at (3.4, 2.55) {$\mu = 0$};

        \fill[blue!14]
            (1.56, 1.56) -- (1.84, 1.84) -- (5.24, -1.56) -- (4.96, -1.84) -- cycle;
        \draw[thick, blue!65!black]
            (1.56, 1.56) -- (4.96, -1.84)
            (1.84, 1.84) -- (5.24, -1.56);
        \draw[thick, blue!65!black, fill=blue!8, rotate around={45:(1.70,1.70)}]
            (1.70, 1.70) ellipse (0.20 and 0.065);
        \draw[thick, blue!65!black, fill=blue!8, rotate around={45:(5.10,-1.70)}]
            (5.10, -1.70) ellipse (0.20 and 0.065);

        \fill[red!14, fill opacity=0.85]
            (3.20, 1.85) -- (3.60, 1.85) -- (3.60, -1.85) -- (3.20, -1.85) -- cycle;
        \draw[thick, red!65!black]
            (3.20, 1.85) -- (3.20, -1.85)
            (3.60, 1.85) -- (3.60, -1.85);
        \draw[thick, red!65!black, fill=red!8]
            (3.40, 1.85) ellipse (0.20 and 0.065);
        \draw[thick, red!65!black, fill=red!8]
            (3.40, -1.85) ellipse (0.20 and 0.065);

        \filldraw[purple!80!black] (3.40, 0) circle (2.5pt);
        \draw[->, thin, purple!80!black] (4.35, 0.42) -- (3.55, 0.06);
        \node[right, purple!80!black, font=\scriptsize] at (4.35, 0.45) {$(w_+^*, U^*)$};

        \node[red!70!black, font=\scriptsize, right] at (3.72, 1.35) {$w_+-1 = 0$};
        \node[blue!70!black, font=\scriptsize, left] at (2.95, -0.95) {$U w_+ -1 = 0$};
    \end{tikzpicture}
    \caption{Projection of the compact-$x_8$ conifold curve \eqref{eq:conifold-cyl} onto the $(x_5, x_7)$-plane, with $(\tilde{S}^1_9, S^1_8)$ winding numbers at the four asymptotic ends. As $\mu \to 0$, the throat shrinks and the curve splits into the flat and flux-tilted cylinders intersecting at the bulk node $(w_+^*, U^*)$.}
    \label{fig:conifold-pinch}
\end{figure}
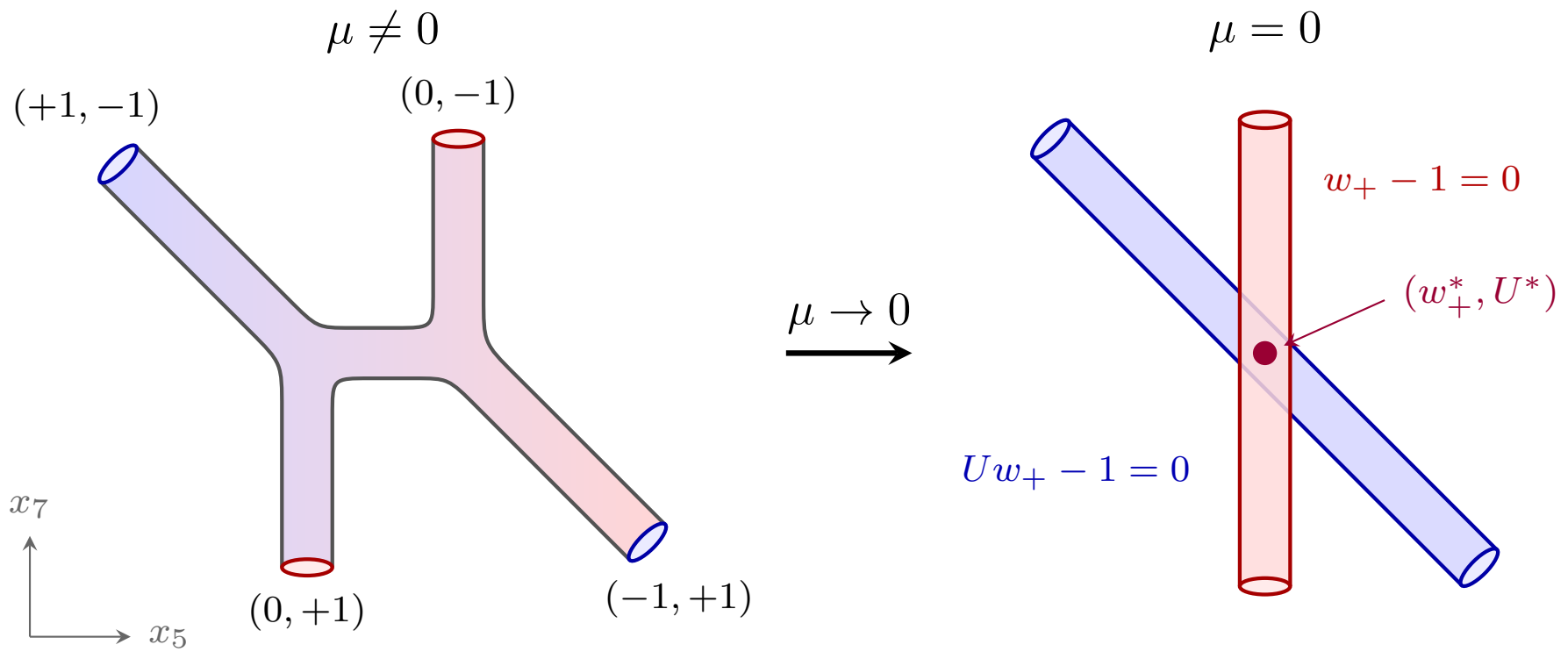

To see why this neck can pinch whereas the non-compact throat of Section~\ref{sec:conifold-noncompact} could not, solve \eqref{eq:conifold-cyl} linearly for $U$:
\begin{equation}
    U(w_+) = \frac{U_0\,w_+ +1}{w_+(1 - w_+)}\,.
\end{equation}
This is a four-punctured $\mathbb{P}^1_{w_+}$ whose punctures carry $(\tilde{S}^1_9, S^1_8)$ winding numbers:
\begin{itemize}
    \item $w_+ \to 0$: \quad $U \to \infty$, \quad winding $(+1, -1)$,
    \item $w_+ \to \infty$: \quad $U \to 0$, \quad winding $(-1, +1)$,
    \item $w_+ \to 1$: \quad $U \to \infty$, \quad winding $(0, -1)$,
    \item $w_+ \to -1 / U_0$: \quad $U \to 0$, \quad winding $(0, +1)$.
\end{itemize}
As $\mu \to 0$ ($U_0 \to -1$), the last two punctures collide at $w_+ = 1$; a loop enclosing them has total winding $(0, -1) + (0, +1) = (0, 0)$ and pinches smoothly in the bulk (Figure~\ref{fig:conifold-pinch}). Conversely, for $|U_0| \gg 1$, across the annulus $|U_0|^{-1} \ll |w_+| \ll 1$ we have $U(w_+) \approx U_0$: a horizontal D6-brane neck with winding $(1, 0)$ wrapping $\tilde{S}^1_9$, whose Type~IIB precursor is a suspended D5-brane.

Defining $X := w_+^{-1} \in \mathbb{C}^*$, $Y := U \in \mathbb{C}^*$, and $u' := u/w_+$, equation \eqref{eq:conifold-cyl} takes the standard Hori--Vafa form of the deformed conifold:
\begin{equation}
    u' v = (\mu-1) + X - Y + \frac{Y}{X}\,.
\end{equation}

\subsection{Route 2: Mirror conifold}
\label{sec:conifold-mirror}

We now apply Route~2 (Section~\ref{sec:route2}) to the Type~IIB configuration of Section~\ref{sec:conifold-compact}. In the large-deformation regime $|U_0| \gg 1$, the suspended D5-brane sits at $x_7 = x_{7,0} := R_8 \log|U_0|$ and has length
\begin{equation}
    \Delta x_5 = L := \tilde{R}_9 \log|U_0| = \tilde{R}_9 \log|\mu - 1|\,.
\end{equation}
The two D7-branes bend across the D5-brane junction as
\begin{equation}
    \phi_5^{\mathrm{L}}(x_7) =
    \begin{cases}
        -L - \dfrac{\alpha'}{R_8 R_9}(x_7 - x_{7,0})\,, & x_7 \gg x_{7,0} \,, \\[6pt]
        -L\,, & x_7 \ll x_{7,0} \,,
    \end{cases}
    \qquad
    \phi_5^{\mathrm{R}}(x_7) =
    \begin{cases}
        0\,, & x_7 \gg x_{7,0} \,, \\[6pt]
        -\dfrac{\alpha'}{R_8 R_9}(x_7 - x_{7,0})\,, & x_7 \ll x_{7,0} \,,
    \end{cases}
    \label{eq:conifold-profiles}
\end{equation}
carrying quantized $T^2_{89}$ worldvolume fluxes
\begin{equation}
    (n_L, n_R) = \begin{cases}
        (0, -1) & \text{for } x_7 \ll x_{7,0}\,, \\
        (-1, 0) & \text{for } x_7 \gg x_{7,0}\,.
    \end{cases}
    \label{eq:conifold-fluxes}
\end{equation}

We take the 4d limit $R_4 \to 0$ (which reduces Route~1 to Type~IIA on $X_3$ and decompactifies $\tilde{S}^1_4 \to \mathbb{R}_{\tilde{4}}$ on Route~2). Under $T_4$ and the M-theory lift on $S^1_{10}$, the two D7-branes become a two-centered Taub--NUT space $\mathrm{TN}_2 \cong \mathrm{Tot}\bigl(\mathcal{O}(-2) \to \mathbb{P}^1\bigr)$ in $(\tilde{4},5,6,10)$ fibered over $\mathbb{R}_{x_7}$, with $\Delta \tilde{x}_4 = \Delta x_6 = 0$. 

At this point, a hyper-K\"ahler structure has to be chosen for the TN$_2$, and we choose it such that the sphere separating the two TN centers is holomorphic, i.e. a $\mathbb{P}^1$. The resulting calibrated K\"ahler area of the exceptional $\mathbb{P}^1$ (fibering $S^1_{10}$ over $x_5 \in [\phi_5^{\mathrm{L}}(x_7), \phi_5^{\mathrm{R}}(x_7)]$) is
\begin{equation}
    t(x_7) = 2\pi R_{10}\bigl(\phi_5^{\mathrm{R}}(x_7) - \phi_5^{\mathrm{L}}(x_7)\bigr) \approx 2\pi R_{10}\left(L + \frac{\alpha'}{R_8 R_9}\,|x_7 - x_{7,0}|\right)\,,
    \label{eq:conifold-area}
\end{equation}
which attains its strict minimum $t_{\mathbb{P}^1} := t(x_{7,0}) = 2\pi R_{10}\tilde{R}_9 \log|\mu - 1|$ at $x_7 = x_{7,0}$, precisely where the suspended D5-brane lifts to an M5-brane wrapping $\mathbb{P}^1$.

Reducing on $S^1_9$ to Type~IIA$'$ turns the M5-brane into an NS5-brane on $\mathbb{P}^1 \subset \mathrm{TN}_2$. Describing each resolved $\mathrm{TN}_2$ slice as the $U(1)_G$ GLSM with fields $(s_1, s_2, y)$ of charges $(+1, +1, -2)$ and D-term $|s_1|^2 + |s_2|^2 - 2|y|^2 = \xi > 0$, the NS5-brane wraps the locus $y = 0$. T-dualizing along $S^1_8$ to Type~IIB replaces $\mathbb{R}_{x_7} \times S^1_8$ by a $\mathbb{C}^*_{\tilde{8}}$-fibration degenerating over $y = 0$:
\begin{equation}
    z_1 z_2 = y\,,
\end{equation}
where $(z_1, z_2)$ carry $U(1)_G$ charges $(a, b)$ with $a + b = -2$. So a full description has the GLSM form
\begin{equation}
    \begin{array}{c|ccccc}
        & s_1 & s_2 & y & z_1 & z_2 \\
        \midrule
        Q_G & 1 & 1 & -2 & a & b 
    \end{array}
\end{equation}
Eliminating $y = z_1 z_2$ gives the four-field GLSM $(s_1, s_2, z_1, z_2)$ with D-term
\begin{equation}
    |s_1|^2 + |s_2|^2 + a|z_1|^2 + b|z_2|^2 = \xi\,.
    \label{eq:conifold-dterm}
\end{equation}
The T-duality circle $\tilde{S}^1_8$ rotates $(z_1, z_2) \mapsto (e^{+i\alpha} z_1, e^{-i\alpha} z_2)$, with moment map $\mu_{\tilde{8}} := |z_1|^2 - |z_2|^2$ monotonically identified with $x_7 - x_{7,0}$ \cite{Aganagic:2009zk, Benini:2009qs, Closset:2018bjz}. Restricting to $y = z_1 z_2 = 0$ and setting $r := |\mu_{\tilde{8}}| \propto |x_7 - x_{7,0}| > 0$:
\begin{itemize}
    \item For $x_7 > x_{7,0}$ ($\mu_{\tilde{8}} = +r$), $z_2 = 0$ and $|z_1|^2 = r$, giving $|s_1|^2 + |s_2|^2 = \xi - a\,r$.
    \item For $x_7 < x_{7,0}$ ($\mu_{\tilde{8}} = -r$), $z_1 = 0$ and $|z_2|^2 = r$, giving $|s_1|^2 + |s_2|^2 = \xi - b\,r$.
\end{itemize}
Matching the symmetric positive slopes of \eqref{eq:conifold-area} requires $-a = -b > 0$. Together with $a + b = -2$, this uniquely fixes $(a, b) = (-1, -1)$, recovering the resolved conifold
\begin{equation}
    \widetilde{X}_3 = \mathrm{Tot}\bigl(\mathcal{O}(-1) \oplus \mathcal{O}(-1) \longrightarrow \mathbb{P}^1\bigr)\,,
\end{equation}
with K\"ahler modulus $t_{\mathbb{P}^1} = 2\pi R_{10}\tilde{R}_9 \log|\mu - 1|$.

\section{Deformed Reid's Pagoda}
\label{sec:pagoda}

We now generalize the compact-$x_8$ conifold construction of Section~\ref{sec:conifold} to the full family of $k$-th Reid's Pagodas,
\[
    uv = z^{2k} - w^2 \qquad (k \ge 1)\,.
\]
These varieties have the following salient features:
\begin{enumerate}
    \item They have $2k-1$ complex structure moduli.
    \item They admit a small resolution that generates only one $\mathbb{P}^1$, i.e.\ a \emph{simple flop}.
    \item In the resolved phase, the variety does not become rigid, but retains $k-1$ complex structure moduli.
\end{enumerate}
The $k$-th Pagoda's defining feature, independent of coordinate choices, is that it is a $\mathbb{C}^*$-fibration with discriminant locus given by two curves intersecting at a \emph{fat point} of height $k$, so the ideal of the singular locus looks like $\bigl(w_+ - 1,\, (U - 1)^k\bigr)$.

We will realize the pagoda as a special point in a family of IIB brane configurations: two D7-branes with $k$ suspended D5-branes between them, and $k$ units of worldvolume flux on one of them.

\subsection{Route 1: the tachyon matrix}
\label{subsec:pagoda_route1}

We order rows and columns as the right D7-brane, the $k$ suspended D5-branes, and the left D7-brane. Consider the $(k+2)\times(k+2)$ tachyon on $\mathbb{C}^*_U\times\mathbb{C}^*_{w_+}$,
\begin{equation}\label{eq:Tk}
T_{k+2}=\begin{pmatrix}
-U^{-k}w_- & -1 & & & \\
 & U-U_1 & -1 & & \\
 & & \ddots & \ddots & \\
1 & & & U-U_k & -1\\
 & \mu_1 & \cdots & \mu_k & -w_+
\end{pmatrix},
\end{equation}
where all empty entries vanish. The D5 block has the same chain form as in \cite{Collinucci:2026kom}. The factor $U^{-k}$ in the right D7-brane entry is its $k$ units of worldvolume flux, and the $\mu_j$ are the couplings of the left D7-brane to the suspended D5-branes. Expanding the determinant gives, for every $k\ge1$,
\begin{equation}\label{eq:detTk}
-U^kw_+\det T_{k+2}=U^kw_+^2-\prod_{j=1}^k(U-U_j)\,w_+ + h(U),
\qquad
h(U)=\sum_{j=1}^k\mu_j\prod_{i<j}(U-U_i).
\end{equation}
Since $U^kw_+$ is a unit on $\mathbb{C}^*_U\times\mathbb{C}^*_{w_+}$, the Route~1 threefold is
\begin{equation}\label{eq:X3pagoda}
uv=U^kw_+^2-\prod_{j=1}^k(U-U_j)\,w_++h(U).
\end{equation}

The entries of \eqref{eq:detTk} have a direct brane interpretation. The coefficient of $w_+^2$ is $U^k$, which does not vanish on $\mathbb{C}^*_U$, so no D5-branes extend to $x_5\to+\infty$. The zeros of the coefficient of $w_+$ are the positions $U_j$ of the $k$ suspended D5-branes, in the regime where the web is well approximated by its tropical limit (Section~\ref{subsec:pagoda_web}). The zeros of $h(U)$, a polynomial of degree at most $k-1$, are the semi-infinite D5-branes extending to $x_5\to-\infty$; they are not rows of $T_{k+2}$.

The asymptotic $T^2_{89}$ fluxes can be read off in the same way. Writing the
curve as $c_2(U)\,w_+^2 + c_1(U)\,w_+ + c_0(U) = 0$, whenever the two D7-branes
are well separated ($|w_+^L| \ll |w_+^R|$), the large (right) root is
approximated by dropping $c_0$ and the small (left) root by dropping
$c_2 w_+^2$:
\begin{equation}
    w_+^R \approx -\frac{c_1(U)}{c_2(U)}\,, \qquad
    w_+^L \approx -\frac{c_0(U)}{c_1(U)}\,.
\end{equation}
Since $|U| = e^{x_7/R_8}$, each polynomial $c_i(U)$ is dominated by its
\emph{highest} power of $U$ as $x_7 \to +\infty$ ($|U| \to \infty$) and by its
\emph{lowest} power of $U$ as $x_7 \to -\infty$ ($|U| \to 0$). Comparing with
the flux-tilted asymptotics $w_+ \sim U^n$ immediately gives
\begin{equation}
    n_R = d(c_1) - d(c_2)\,, \qquad n_L = d(c_0) - d(c_1)\,,
\end{equation}
where $d(c_i)$ denotes the highest power of $U$ in $c_i(U)$ for
$x_7 \to +\infty$, and the lowest power for $x_7 \to -\infty$ (equivalently,
the slopes of the tropical curve are dual to the edges of its Newton polygon).
For \eqref{eq:X3pagoda}, where $c_2 = U^k$, $c_1$ spans $U^0$ to $U^k$, and
$c_0 = h(U)$ generically spans $U^0$ to $U^{k-1}$, this yields
$(n_L, n_R) = (-1, 0)$ as $x_7 \to +\infty$ and $(n_L, n_R) = (0, -k)$ as
$x_7 \to -\infty$.

The family has $2k$ parameters $(U_j,\mu_j)$. One combination is the overall translation $U\to\lambda U$ along $x_7+ix_8$, which preserves the form of \eqref{eq:detTk} after an overall rescaling. The remaining $2k-1$ match the number of complex structure deformations of the $k$-th pagoda.

For $k=1$, the tachyon reads
\begin{equation}
T_3=\begin{pmatrix}
-U^{-1}w_- & -1 & 0\\
1 & U-U_1 & -1\\
0 & \mu_1 & -w_+
\end{pmatrix},
\qquad
-Uw_+\det T_3=Uw_+^2-(U-U_1)\,w_++\mu_1 ,
\end{equation}
which reproduces the conifold \eqref{eq:conifold-cyl} for $\mu_1=1$ and $U_1=U_0$.

\paragraph{Factorized locus and the pagoda point.}
The curve \eqref{eq:detTk} contains the flat brane $w_+=1$ as a component precisely when $\prod_j(U-U_j)=U^k+h(U)$. It then factorizes as
\begin{equation}\label{eq:factorized}
uv=(w_+-1)\big(U^kw_+-h(U)\big),
\end{equation}
i.e.\ into the flat D7-brane $w_+=1$ and the tilted D7-brane $U^kw_+=h(U)$. The two meet at the zeros of $U^k-h(U)$. Since $\deg h\le k-1$, this is a monic polynomial of degree $k$, so the two branes meet at $k$ points counted with multiplicity; for generic $h$ these are $k$ distinct conifold points.

The pagoda point is reached when all $k$ intersection points coincide at $U=1$, i.e.\ $h(U)=U^k-(U-1)^k$. Dividing by $U^k$, the tilted brane becomes
\begin{equation}
w_+=1-\big(1-U^{-1}\big)^k ,
\end{equation}
which for $k=1$ is the tilted brane $Uw_+=1$ of Section~\ref{sec:conifold-compact}. In the coordinates $y:=w_+-1$ and $z:=1-U^{-1}$, the flat and tilted branes are $y=0$ and $y=-z^k$. Absorbing the unit $U^k$ into $u$, the threefold becomes
\begin{equation}
uv=y\big(y+z^k\big)=\Big(y+\tfrac12z^k\Big)^2-\tfrac14z^{2k},
\end{equation}
an exact $k$-th Reid's pagoda singularity at $(U,w_+)=(1,1)$. At this point the parameters $U_j$ of the tachyon are the roots of $2U^k-(U-1)^k$; they are not D5-brane positions here, since on the factorized locus the two D7-branes intersect rather than being connected by suspended D5-branes.

\subsection{Large-deformation brane web}
\label{subsec:pagoda_web}

To identify the Type~IIB brane configuration entering Route~2, we consider \eqref{eq:X3pagoda} in the regime where the suspended D5-branes are long: $|U_j|\approx|U_*|\gg1$, while the coefficients of $h$ are of order one ($\Delta x_6=0$). As for the conifold, the suspended D5-branes then sit at $x_7\approx x_{7,0}:=R_8\log|U_*|$ and have length $L:=\tilde R_9\log|U_*|$. Recall that a D7-brane with $n$ units of flux has slope $dx_5/dx_7=n\,\tilde R_9/R_8$.
\begin{itemize}
\item \emph{Semi-infinite D5-branes:} the $k-1$ zeros of $h$, at $x_7\approx0$, extending to $x_5\to-\infty$ from the left D7-brane.
\item \emph{Suspended D5-branes:} the $k$ zeros $U_j$ of the coefficient of $w_+$, at $x_7\approx x_{7,0}$, stretching from the left D7-brane at $x_5\approx-L$ to the right D7-brane at $x_5\approx0$.
\item \emph{Asymptotic $T^2_{89}$ fluxes:}
\begin{equation}\label{eq:pagodafluxes}
(n_L,n_R)=
\begin{cases}
(0,-k), & x_7\ll0,\\
(k-1,-k), & 0\ll x_7\ll x_{7,0},\\
(-1,0), & x_7\gg x_{7,0} .
\end{cases}
\end{equation}
\end{itemize}
The two outer values follow from the rule above. The middle one follows from flux conservation: the $k-1$ semi-infinite D5-branes shift $n_L$ from $0$ to $k-1$, and the $k$ suspended D5-branes transfer $k$ units of flux from the right D7-brane to the left one. For $k=1$ the middle interval is absent, and \eqref{eq:pagodafluxes} reduces to the fluxes of Section~\ref{sec:conifold-mirror}.

\begin{figure}[htbp]
\centering
\begin{tikzpicture}[scale=1.05, >=stealth]
    \draw[->, gray!60] (-5.0, 0) -- (4.6, 0) node[right, black] {$x_5$};
    \draw[->, gray!60] (0, -2.2) -- (0, 3.6) node[above, black] {$x_7$};

    \node[below right, font=\small, gray!80] at (-3.0, -0.02) {$-kL$};
    \node[below, font=\small, gray!80] at (-1.5, -0.05) {$-L$};
    \node[right, font=\small, gray!80] at (0.05, 1.8) {$x_{7,0}$};

    \draw[very thick, red!75!black] (-3.0, -2.0) -- (-3.0, 0) -- (-1.5, 1.5) -- (-3.3, 3.3);
    \node[left, red!75!black, font=\small] at (-3.08, -1.6) {$\mathrm{D7}_L\;(n_L = 0)$};
    \node[above left, red!75!black, font=\small] at (-2.4, 0.75) {$n_L = k-1$};
    \node[left, red!75!black, font=\small] at (-2.65, 2.45) {$n_L = -1$};

    \draw[very thick, blue!75!black] (4.0, -0.5) -- (0, 1.5) -- (0, 3.3);
    \node[right, blue!75!black, font=\small] at (0.08, 2.8) {$\mathrm{D7}_R\;(n_R = 0)$};
    \node[above right, blue!75!black, font=\small] at (2.2, 0.55) {$n_R = -k$};

    \draw[very thick, teal!80!black] (-4.8, 0) -- (-3.0, 0);
    \node[below, teal!80!black, font=\small, align=center] at (-4.0, -0.08) {$k-1$\\ semi-inf.\ D5s};

    \draw[very thick, orange!85!black] (-1.5, 1.5) -- (0, 1.5);
    \node[below, orange!85!black, font=\small, align=center] at (-0.75, 1.42) {$k$ suspended\\ D5s};

    \fill[black] (-3.0, 0) circle (2pt);
    \fill[black] (-1.5, 1.5) circle (2pt);
    \fill[black] (0, 1.5) circle (2pt);
\end{tikzpicture}
\caption{Brane web for the deformed $k$-th Reid's Pagoda in the regime where the suspended D5-branes are long, with $x_5$ horizontal and $x_7$ vertical (drawn for $k=2$). The $k$ suspended D5-branes stretch horizontally between $\mathrm{D7}_L$ and $\mathrm{D7}_R$ at $x_7 \approx x_{7,0}$, while the $k-1$ semi-infinite D5-branes extend to $x_5 \to -\infty$ at $x_7 \approx 0$.}
\label{fig:pagoda_web}
\end{figure}
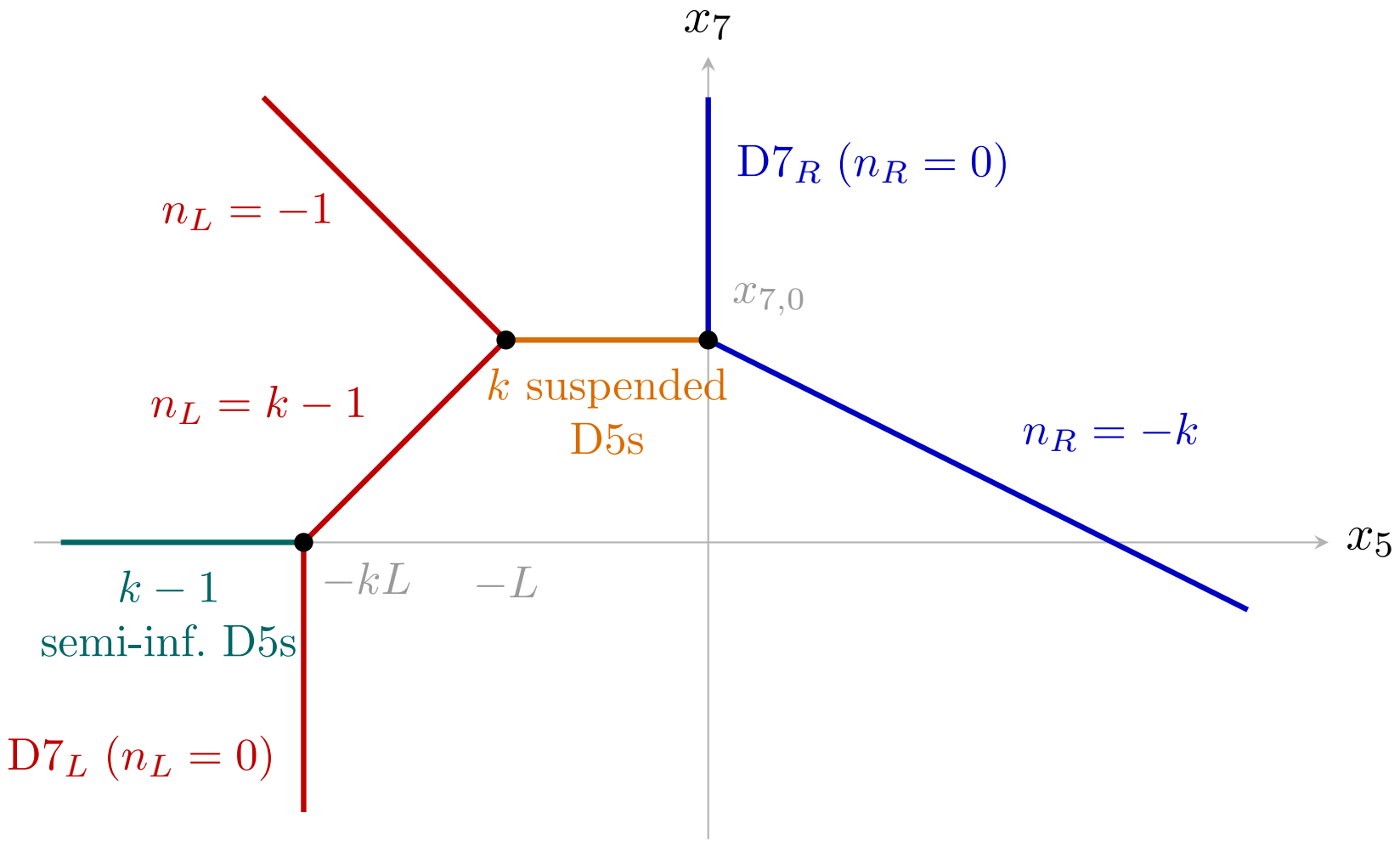

\begin{figure}[htbp]
\centering
\begin{tikzpicture}[scale=1.05]
    \begin{scope}[xshift=0cm]
        \draw[step=1cm, gray!25, very thin] (-0.3,-0.3) grid (2.4,1.4);
        \fill[blue!10] (0,0) -- (1,0) -- (2,1) -- (1,1) -- cycle;
        \draw[thick, blue!75!black] (0,0) -- (1,0) -- (2,1) -- (1,1) -- cycle;
        \draw[dashed, gray] (1,0) -- (1,1);
        \foreach \p in {(0,0),(1,0),(2,1),(1,1)}
            \fill[black] \p circle (2.2pt);
        \node[below, font=\small] at (1.0, -0.45) {$k = 1$ (Conifold)};
        \node[below, font=\footnotesize, gray!80] at (1.0, -0.9) {$I=0,\; h^{1,1}=1$};
    \end{scope}

    \begin{scope}[xshift=3.8cm]
        \draw[step=1cm, gray!25, very thin] (-0.3,-0.3) grid (2.4,2.4);
        \fill[blue!10] (0,0) -- (1,0) -- (2,2) -- (1,2) -- (0,1) -- cycle;
        \draw[thick, blue!75!black] (0,0) -- (1,0) -- (2,2) -- (1,2) -- (0,1) -- cycle;
        \foreach \p in {(0,0),(1,0),(2,2),(1,2),(0,1)}
            \draw[dashed, gray] (1,1) -- \p;
        \foreach \p in {(0,0),(1,0),(2,2),(1,2),(0,1)}
            \fill[black] \p circle (2.2pt);
        \fill[red!80!black] (1,1) circle (2.6pt);
        \node[below, font=\small] at (1.0, -0.45) {$k = 2$ (Local $\mathrm{dP}_2$)};
        \node[below, font=\footnotesize, gray!80] at (1.0, -0.9) {$I=1,\; h^{1,1}=3$};
    \end{scope}

    \begin{scope}[xshift=7.8cm]
        \draw[step=1cm, gray!25, very thin] (-0.3,-0.3) grid (2.4,4.4);
        \fill[blue!10] (0,0) -- (1,0) -- (2,4) -- (1,4) -- (0,3) -- cycle;
        \draw[thick, blue!75!black] (0,0) -- (1,0) -- (2,4) -- (1,4) -- (0,3) -- cycle;
        \draw[dashed, gray] (1,0) -- (1,4);
        \foreach \y in {1,2,3} {
            \draw[dashed, gray] (2,4) -- (1,\y);
            \draw[dashed, gray] (1,\y) -- (0,\y);
            \draw[dashed, gray] (1,\y) -- (0,\y-1);
        }
        \foreach \p in {(0,0),(1,0),(0,1),(0,2),(0,3),(1,4),(2,4)}
            \fill[black] \p circle (2.2pt);
        \foreach \y in {1,2,3}
            \fill[red!80!black] (1,\y) circle (2.6pt);
        \node[left, font=\scriptsize] at (0,0) {$(0,0)$};
        \node[below, font=\scriptsize] at (1,0) {$(1,0)$};
        \node[left, font=\scriptsize] at (0,3) {$(0,k-1)$};
        \node[above, font=\scriptsize] at (1,4) {$(1,k)$};
        \node[right, font=\scriptsize] at (2,4) {$(2,k)$};
        \node[below, font=\small] at (1.0, -0.45) {General $k$ ($k=4$)};
        \node[below, font=\footnotesize, gray!80] at (1.0, -0.9) {$I=k-1,\; h^{1,1}=2k-1$};
    \end{scope}
\end{tikzpicture}
\caption{Toric diagram $\mathcal{N}_k$ of the mirror threefold $\widetilde{X}_3$ (exact graph dual of Figure~\ref{fig:pagoda_web}, with horizontal coordinate the power of $w_+$ and vertical coordinate the power of $U$). Red dots mark the $k-1$ interior lattice points $(1,1),\dots,(1,k-1)$ corresponding to compact divisors.}
\label{fig:pagoda_toric}
\end{figure}
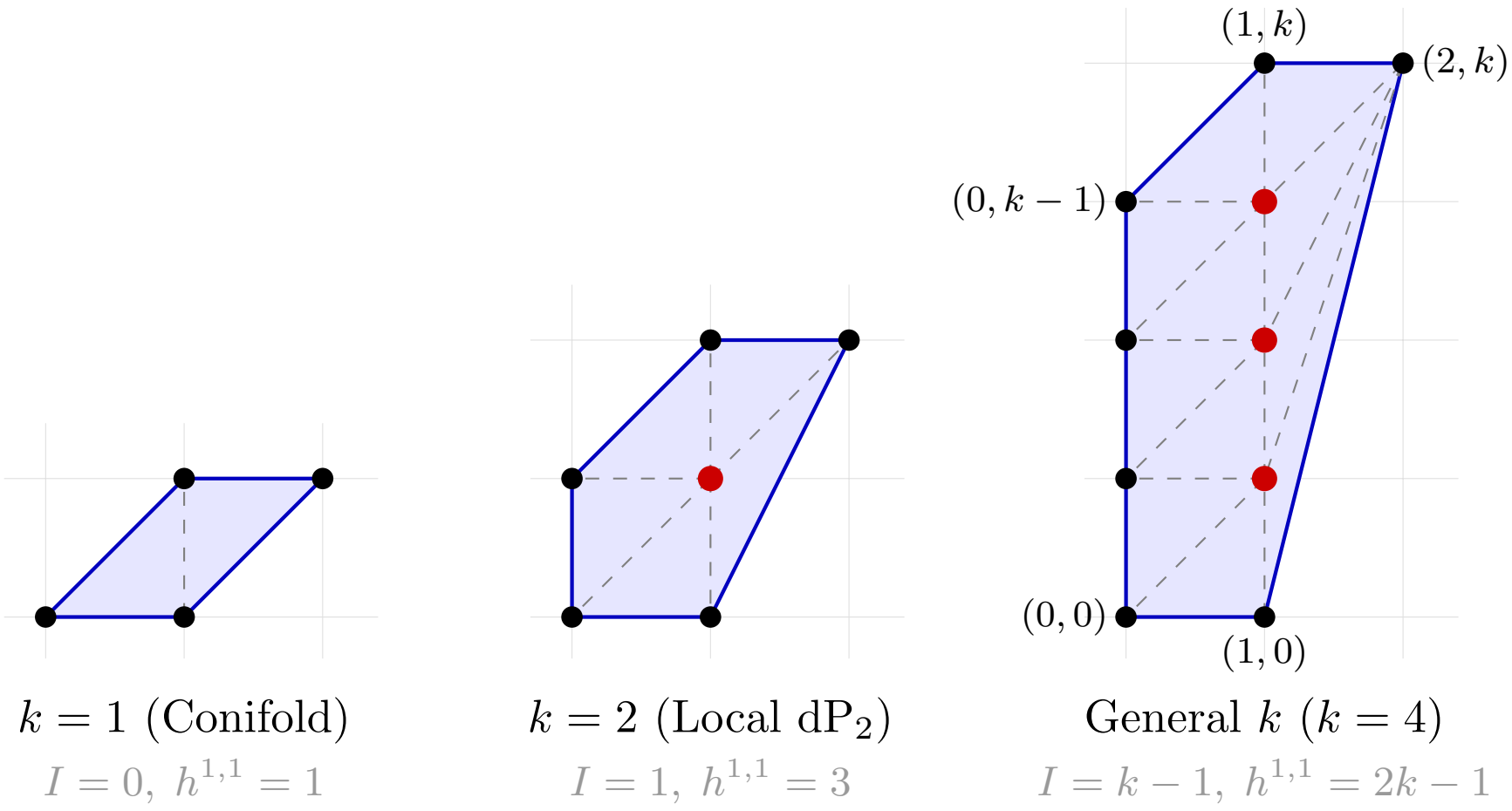

\subsection{\texorpdfstring{Route 2: Mirror threefold $\widetilde{X}_3$}{Route 2: Mirror threefold X3}}
\label{subsec:pagoda_route2}

Since \eqref{eq:X3pagoda} has the form $uv=F(U,w_+)$ on $(\mathbb{C}^*)^2$, its mirror is already known from \cite{Hori:2000kt}: the toric Calabi--Yau threefold whose toric diagram is the Newton polygon of $F$ (Figure~\ref{fig:pagoda_toric}). Route~2 provides a physical derivation of this mirror from the brane web of Section~\ref{subsec:pagoda_web}.

Applying Route~2 ($T_4 \to \text{M-theory lift on } S^1_{10} \to \text{reduction on } S^1_9 \to T_8$) to this IIB web proceeds identically to Section~\ref{sec:conifold-mirror}:

\begin{enumerate}
    \item \textbf{$T_4$ and M-theory lift:} The two D7-branes separated by $\Delta x_5 = L > 0$ ($\Delta x_6 = 0$) lift to resolved $\mathrm{TN}_2 = \mathrm{Tot}\bigl(\mathcal{O}(-2) \to \mathbb{P}^1\bigr)$, described as the symplectic quotient $\mathbb{C}^3_{s_1, s_2, y} \mathbin{/\!/}_\xi U(1)_G$ with charges $Q_G(s_1, s_2, y) = (+1, +1, -2)$ and FI parameter $\xi \propto L > 0$. The $k$ suspended D5-branes lift to $k$ M5-branes wrapping the compact sphere $\mathbb{P}^1 = \{y = 0\}$, while the $k - 1$ semi-infinite D5-branes lift to $k - 1$ M5-branes wrapping the left cigar $C_L = \{s_1 = 0\}$.

    \item \textbf{Reduction on $S^1_9$ and $T_8$:} Reducing on $S^1_9$ turns the M5-branes into Type~IIA NS5-branes on $D_{\mathrm{NS5}} = k[\mathbb{P}^1] + (k - 1)[C_L] \subset \mathrm{TN}_2$. T-dualizing along $S^1_8$ introduces the conic-fibration coordinates $(z_1, z_2)$ whose $U(1)_G$ charges we fix heuristically, by the same slope matching as in Section~\ref{sec:conifold-mirror}: the $\mathbb{P}^1$ area grows with slope $|n_R-n_L|$ on either side, which by \eqref{eq:pagodafluxes} equals $1$ for $x_7\gg x_{7,0}$ and $k$ for $x_7\ll0$, so that $Q_G=-|n_R-n_L|$:
    \begin{equation}
        Q_G(z_1) = -1\,, \qquad Q_G(z_2) = -k\,.
    \end{equation}
    In the limit where the NS5-branes coincide in $x_7$, the resulting mirror threefold $\widetilde{X}_3$ is the hypersurface
    \begin{equation}
        \widetilde{X}_3:\qquad z_1 z_2 = y^k\, s_1^{k-1} \quad \subset \quad \mathbb{C}^5_{s_1, s_2, y, z_1, z_2} \mathbin{/\!/}_\xi U(1)_G\,,
        \label{eq:pagoda_mirror}
    \end{equation}
    with $U(1)_G$ charge table
    \begin{equation}
        \begin{array}{c|ccccc|c}
            \toprule
            & s_1 & s_2 & y & z_1 & z_2 & z_1 z_2 - y^k s_1^{k-1} \\
            \midrule
            Q_G & +1 & +1 & -2 & -1 & -k & -(k+1) \\
            \bottomrule
        \end{array}
    \end{equation}
\end{enumerate}

The homogeneity condition $Q_G(z_1 z_2) = Q_G(y^k s_1^{k-1}) = -(k+1)$ and the Calabi--Yau condition $\sum Q_{\mathrm{fields}} - Q_{\mathrm{eq}} = 0$ hold identically for all $k \ge 1$.
\begin{itemize}
    \item At $k = 1$, \eqref{eq:pagoda_mirror} reduces to $z_1 z_2 = y$; eliminating $y$ leaves $(s_1, s_2, z_1, z_2)$ with charges $(+1, +1, -1, -1)$, recovering the resolved conifold $\mathrm{Tot}\bigl(\mathcal{O}(-1) \oplus \mathcal{O}(-1) \to \mathbb{P}^1\bigr)$.
    \item For $k \ge 2$, the locus $\{y = 0\} \subset \widetilde{X}_3$ carries a curve of $A_{k-1}$ singularities ($z_1 z_2 = y^k$), while $\{s_1 = 0\}$ carries a line of $A_{k-2}$ singularities ($z_1 z_2 = s_1^{k-1}$). Separating the $k$ suspended NS5-branes and $k - 1$ semi-infinite NS5-branes along $x_7$ crepantly resolves both loci, introducing $k - 1$ compact divisors and yielding a smooth toric Calabi--Yau threefold with $1 + (k - 1) + (k - 1) = 2k - 1$ K\"ahler moduli (e.g.\ local $\mathrm{dP}_2$ at $k = 2$). This matches the Newton polygon of \eqref{eq:X3pagoda} under Hori--Vafa mirror symmetry.
\end{itemize}

\paragraph{Remark on the resolved phase (speculative).}

On the factorized locus \eqref{eq:factorized} at the Pagoda point,
turning on $\Delta x_6 \neq 0$ separates the two D7-branes transversely and
lifts them on Route~2 to a \emph{deformed} $\mathrm{TN}_2$
($u_1 u_2 = v^2 - \epsilon^2$, with $\epsilon \propto \Delta x_6 + i\Delta\tilde{x}_4$). The setup carries zero suspended NS5-branes and $k - 1$ semi-infinite NS5-branes on
the left cigar $C_L = \{u_1 = 0,\, v = -\epsilon\}$. 

Away from $x_7 \approx 0$,
the relative $T^2_{89}$ worldvolume flux $n_R - n_L$ between the two D7-branes
uplifts to $G_4$ flux on $S^2 \times T^2_{89}$ and reduces on $S^1_9$ to
$|n_R - n_L|$ units of NS-NS flux $H_3$ threading $S^2 \times S^1_8$, where
$S^2 \subset \mathrm{TN}_2$ is the compact 2-sphere. Under $T_8$, this $H_3$
flux is traded for the first Chern number $|c_1(\tilde{S}^1_8)| = |n_R - n_L|$
of the dual circle bundle $\tilde{S}^1_8 \to S^2$. Consequently, the total
space of the $\tilde{S}^1_8$ fibration over $S^2$ interpolates from the lens
space $S^3/\mathbb{Z}_k$ ($|c_1| = k$) at $x_7 \to -\infty$ to $S^3$
($|c_1| = 1$) at $x_7 \to +\infty$ across the $k - 1$ degeneration walls
along $C_L$ (reducing for $k = 1$ to the deformed conifold $T^* S^3$). The
$x_7$-positions of these $k - 1$ walls supply the $k - 1$ K\"ahler moduli
mirror to the complex structure deformations of the resolved $k$-th Pagoda,
while $\epsilon$ provides the single complex structure modulus.

\section{Conclusions}
\label{sec:conclusions}

We have shown how a single Type~IIB configuration of two D7-branes with quantized $T^2_{89}$ worldvolume flux and $k$ suspended D5-branes allows us to construct the deformed $k$-th Reid's Pagoda and its mirror. Via Route~1, the $(k+2)\times(k+2)$ tachyon matrix \eqref{eq:Tk} produces the full $(2k-1)$-parameter deformation family \eqref{eq:X3pagoda} containing the exact $k$-th Pagoda singularity in the bulk of $(\mathbb{C}^*)^2$; via Route~2, the same brane web dualizes directly to the toric mirror threefold $\widetilde{X}_3$ in \eqref{eq:pagoda_mirror} (e.g.\ local $\mathrm{dP}_2$ for $k=2$). 

What is curious about this pair of duality routes is that it effectively executes a reverse Hori--Vafa mirror map. Normally, we think of Hori--Vafa as a gadget that takes a GLSM for a toric variety and produces a LG model, which describes some hypersurface of the form $uv = P(X, Y)$, for cylindrical variables $(X, Y)$. Here, something peculiar happens: we start with a toric variety $X$, whose mirror should be non-toric, deform it via incorporation of 7-branes to something non-toric like the Pagoda, now in the form of a hypersurface, and finally obtain its mirror, which turns out to be toric.

Several open directions remain. First, Route~2 is derived in the large-deformation regime, where the
identification of the K\"ahler parameters of $\widetilde X_3$ with brane
lengths is classical. Locating the Pagoda point itself inside the K\"ahler
moduli space of $\widetilde X_3$ for $k\ge2$ requires the full mirror map, and
we expect worldsheet instanton corrections to play a role there. 
Second, a quantitative analysis of the resolved Pagoda mirror, constructing the holomorphic 3-form, periods, and special Lagrangian 3-cycles on the $S^3/\mathbb{Z}_k \leftrightarrow S^3$ geometry sketched at the end of Section~\ref{subsec:pagoda_route2}, would help understand the $n_{g=0}^{d=1} = k$ BPS spectrum. Finally, applying Route~2 to setups with NS5-branes or general $[p,q]$ 7-branes would allow one to construct mirrors of genuinely non-toric threefolds beyond the Hori--Vafa class.

\section*{Acknowledgements}
I would like to thank Roberto Valandro for countless discussions on local mirror symmetry. In this project, I have made extended use of Claude (Anthropic) and Gemini (Google), which assisted in developing several technical steps in this work, and in improving several key conceptual steps. All arguments were subsequently checked and developed by the author, who takes full responsibility for the content.

The research of A.C.\ is supported by IISN-Belgium (convention 4.4503.15) and through an ARC advanced project.

\begingroup\raggedright\endgroup

\end{document}